\pdfoutput=1
\documentclass[aps,prapplied,twocolumn,floatfix,superscriptaddress,longbibliography]{revtex4-2}
\usepackage{graphicx}
\usepackage{amsmath,amssymb}
\usepackage{bm}
\usepackage{xcolor}
\usepackage[colorlinks=true,linkcolor=blue,citecolor=blue,urlcolor=blue]{hyperref}
\graphicspath{{figure/}}
\newcommand{\Jref}{J_{\rm ref}}
\newcommand{\JT}{J_{\rm T}}
\newcommand{\JF}{J_{\rm FPE}}
\newcommand{\Ju}{10^{11}~\mathrm{A/m^2}}

\begin{document}

\title{Error budget of a closed-form switching formula for in-plane spin-orbit-torque memory}

\author{Chun-Yeol You}
\email{cyyou@dgist.ac.kr}
\affiliation{Department of Physics and Chemistry, DGIST (Daegu Gyeongbuk Institute of Science and Technology),
Daegu 42988, Republic of Korea}

\date{\today}

\begin{abstract}
The closed-form switching-probability formula of Taniguchi \textit{et al.} [Phys.\ Rev.\ B \textbf{106}, 104431 (2022)],
used to set write currents for in-plane (type-Y) spin-orbit-torque memory, rests on two approximations: a linearized
escape time and thermal noise retained only in the initial state. They were argued to compensate each other, but the
residual error has not been quantified. We quantify it with stochastic Landau-Lifshitz-Gilbert (sLLG) simulations
and an energy-space Fokker-Planck equation (FPE) that keeps the noise throughout the pulse, separating the two error
sources with a deterministic intermediate model. For the original device ($\Delta_0 = 431$, damping
$\alpha = 0.033$), the errors largely cancel: the median switching current stays within 3\% of sLLG from 1 to
500~ns, but at $\alpha = 0.005$ the error reaches about 10\% at 1~ns. At a memory-scale $\Delta_0 = 60$, noise during
the pulse dominates the error beyond the shortest pulses, and the formula overestimates the median by 4--7\% at the longest
pulses within its domain of validity. At a write error rate (WER) of $10^{-9}$, both approximations shrink and cancel
again: the formula agrees with the FPE to within about 1\% at all pulse widths computed from 3 to 50~ns
($\Delta_0 = 431$) and 100~ns ($\Delta_0 = 60$). For a device without interface anisotropy, however, it
underestimates the median by 3--5\% from 10~ns on and the current required for $\mathrm{WER} = 10^{-9}$ by 3--7\%
from 30~ns on. Including the FPE tail bias, measured against sLLG down to $\mathrm{WER} = 10^{-6}$ and extrapolated, the
formula's write current for $\mathrm{WER} = 10^{-9}$ lies within an estimated 3.5\% (1$\sigma$) of sLLG for the original
device (3--10~ns), mostly on the low side. Contrary to the formula's premise, the initial state determines at most
about half of the outcome variance, even for the shortest pulses tested.
\end{abstract}

\maketitle

\section{Introduction}

\begin{figure*}
\includegraphics[width=0.9\textwidth]{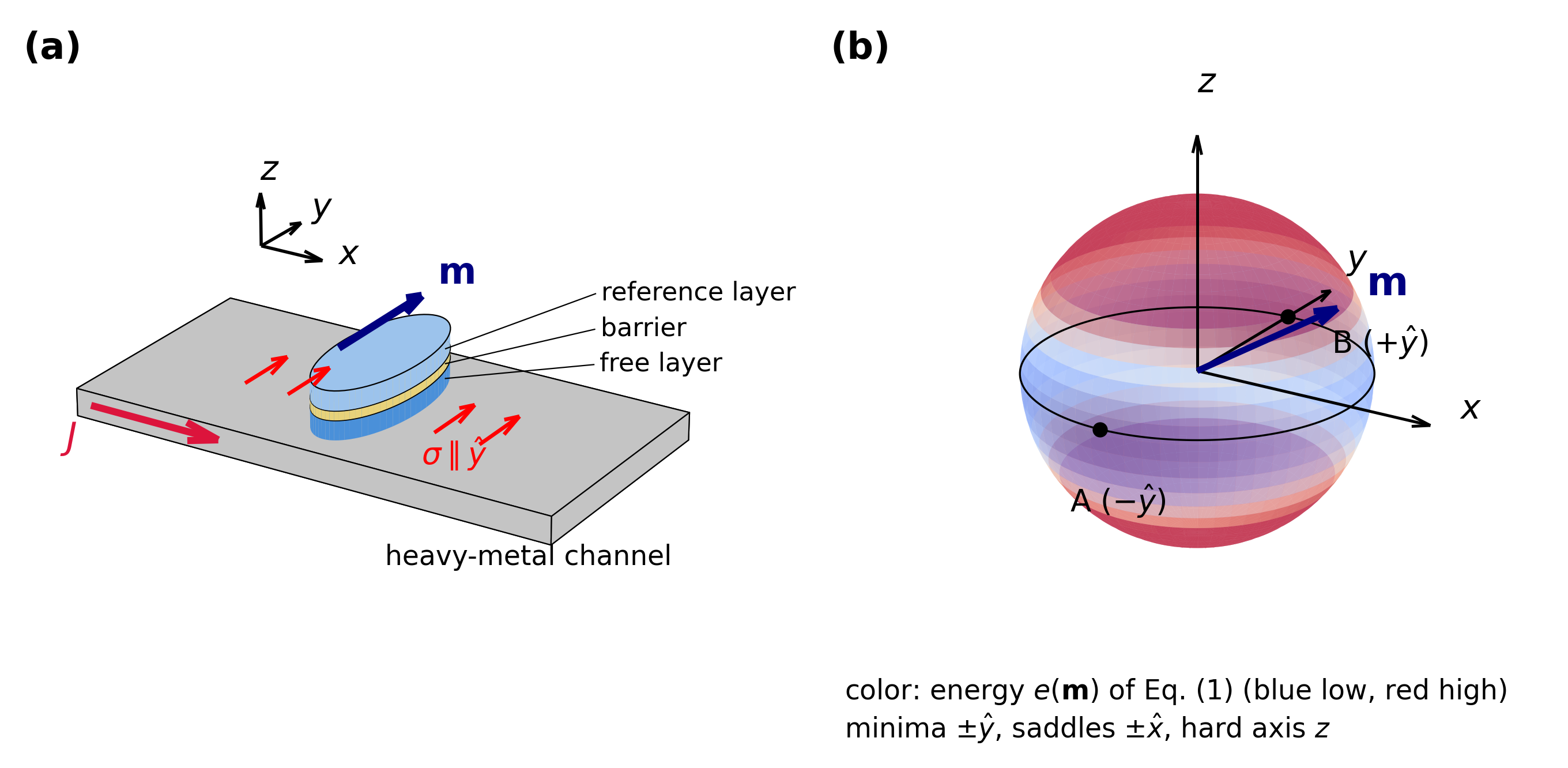}
\caption{\label{fig:device}(a) Type-Y SOT cell: a charge current $J$ along $x$ in the heavy-metal channel injects
spins polarized along $\hat y$ ($\bm\sigma$) into the free layer, the bottom layer of the pillar, whose easy axis is
$y$; $z$ is the film normal. The free-layer magnetization $\bm m$ is drawn above the pillar for clarity. (b) Unit
sphere of the free-layer magnetization $\bm m$, colored by the energy $e(\bm m)$ of Eq.~(\ref{eq:energy}): minima A
($-\hat y$, initial state) and B ($+\hat y$, switched state), saddles at $\pm\hat x$. Drawn with a script written
with an AI coding assistant (see AI Use Disclosure).}
\end{figure*}

Spin-orbit-torque (SOT) magnetic random-access memory switches the free layer of a magnetic tunnel junction via an
in-plane charge current in an adjacent heavy-metal channel rather than through the tunnel barrier. Decoupling the write
and read paths enables fast, high-endurance operation, making SOT devices leading candidates for next-generation
embedded and cache memories~\cite{Liu2012Science,Pai2012,Garello2013,Manchon2019,Shao2021,Cubukcu2018}. In the
type-Y geometry [Fig.~\ref{fig:device}(a)], the free layer is magnetized in plane along the spin polarization of the
injected spin current~\cite{Liu2012Science,Fukami2016,Isogami2021,Shiokawa2021}. The damping-like torque then acts
analogously to the anti-damping torque in spin-transfer-torque (STT) switching~\cite{Sun2000,Koch2004}, requiring a
write current above a pulse-width-dependent threshold.

In practical memory design, selecting the write current is a critical optimization problem. An array must keep the
write error rate (WER)---the probability that a cell fails to switch during a write pulse---below roughly $10^{-9}$,
while every additional percent of write current increases switching energy and Joule heating in the heavy-metal
channel. Consequently, the target write current must be set with minimal margin. As shown for STT memory, defining the
critical current through a target error rate rather than the zero-temperature threshold substantially shifts the
energy-optimal operating point~\cite{Baek2019}. Because error rates of $10^{-9}$ are far beyond the reach of
brute-force stochastic simulations, designers must rely on rare-event methods~\cite{Yu2019}, Fokker-Planck equation
(FPE) solvers, or analytical switching-probability formulas. Closed-form expressions are the most practical design
tool, yet an unquantified error of even a few percent translates directly into wasted write energy (if overestimated)
or failed writes (if underestimated). Assessing the true error of such formulas against an accurate solution of the
same physical model is therefore essential for reliable device engineering.

The switching probability $P(J, t_p)$, as a function of current density $J$ and pulse width $t_p$, is well understood
in two asymptotic limits. For long pulses, switching is thermally activated and follows $1 - P = \exp(-\lambda_1 t_p)$,
with the escape rate $\lambda_1$ obtained from the
FPE~\cite{Brown1963,Hanggi1990,Apalkov2005,TaniguchiImamura2011,Taniguchi2013inplane,Newhall2013,Pinna2013TMAG,Pinna2013PRB}.
For short pulses, switching is dynamical: the outcome is assumed to be determined by the thermal initial state, and
closed-form expressions follow from the deterministic escape
time~\cite{Sun2000,Koch2004,He2007,Butler2012,Bedau2010,Shukla2020}. One-dimensional FPE solutions relate the
switching-time distribution width to damping~\cite{Moon2018} and determine the current needed for a target error
rate~\cite{Baek2019}, but they are restricted to axially symmetric (perpendicular) geometries. Numerical FPE studies of
SOT have similarly focused on perpendicular magnetization~\cite{XieX2025,Bhowmik2026,GarciaRedondo2026}, while
field-free schemes have been examined with stochastic Landau-Lifshitz-Gilbert (sLLG)
simulations~\cite{Taniguchi2023,Mishra2024,Ray2025}. For in-plane free layers with biaxial anisotropy, Taniguchi
\textit{et al.}~\cite{Taniguchi2022} derived a dynamical-regime formula [their Eq.~(23);
Eq.~(\ref{eq:eq23}) below] and demonstrated agreement with sLLG simulations and experiments. They identified its two
underlying approximations---a linearized escape time and thermal noise retained only in the initial state---and argued
that the two play opposite roles, explaining the apparent accuracy. However, because solving the full FPE is
challenging, the formula has been validated only by overall agreement, and the compensation of its approximations
remains purely qualitative. Consequently, three design-critical questions remain open: (a) how large the residual error
of Eq.~(\ref{eq:eq23}) actually is and where it originates; (b) whether this error compensation persists for smaller,
memory-scale thermal stability factors and different device geometries; and (c) how accurate the formula remains at
the low WERs ($\sim 10^{-9}$) where write currents are set. Question (b) is particularly pressing because the device
studied in Ref.~\cite{Taniguchi2022} has a thermal stability factor of $\Delta_0 = 431$, which is much larger than the
$\Delta_0 \approx 60$, a value in the range used for memory cells.

Here, we address these open questions and establish a quantitative error budget for Eq.~(\ref{eq:eq23}) on the
macrospin model of Ref.~\cite{Taniguchi2022}. Because the damping-like torque of type-Y SOT shares the same form as
easy-axis-polarized STT, the orbit-averaged (energy-space) FPE developed for in-plane
STT~\cite{Apalkov2005,Newhall2013,Taniguchi2013inplane,Pinna2013PRB} applies directly and retains the thermal noise
during the pulse neglected by Eq.~(\ref{eq:eq23}). Requiring only about one second per current, this FPE solver
reaches $\mathrm{WER} = 10^{-9}$ directly, and we benchmark it against large-scale sLLG simulations ($10^5$
trajectories per current) that reproduce the published data. To test generality, we examine three devices
(Table~\ref{tab:devices}): device~A, the original device of Ref.~\cite{Taniguchi2022} ($\Delta_0 = 431$); device~B, a
memory-scale variant with the same anisotropy fields but $\Delta_0 = 60$; and device~C, a device without interface
anisotropy, modeled with a larger effective out-of-plane demagnetizing field, $h_d = H_d/H_K = 30$ ($\Delta_0 = 200$,
$\alpha = 0.02$). The novelty and main contributions of this work are fivefold: (i) mapping the residual error of
Eq.~(\ref{eq:eq23}) over three decades of pulse width for two damping constants against an sLLG reference; (ii) turning
the qualitative compensation argument of Ref.~\cite{Taniguchi2022} into measured error sizes by separating
linearization error from in-pulse noise via an intermediate deterministic model~\cite{Shukla2020}; (iii) testing
whether this compensation survives at memory-scale $\Delta_0$ and in the absence of interface anisotropy;
(iv) extending the error budget to $\mathrm{WER} = 10^{-9}$, cross-checked with sLLG down to $10^{-6}$; and
(v) directly testing the formula's physical premise---that the initial state fixes the outcome---using the committor
of the backward FPE, which also clarifies the quantitative origin of the skew reversal with pulse width observed in STT
switching~\cite{Zhao2012}.

Our results reveal a striking contrast between median switching currents and low-WER tails. At the target error rate
of $\mathrm{WER} = 10^{-9}$, Eq.~(\ref{eq:eq23}) holds up remarkably well: both approximations shrink in the tail and
cancel again, keeping the formula within about 1\% of the FPE at all pulse widths computed from 3 to 50~ns for
$\Delta_0 = 431$ (Table~\ref{tab:tails}) and from 3 to 100~ns for $\Delta_0 = 60$ (Table~\ref{tab:gen}). For
device~C, however, the formula underestimates the current required for $\mathrm{WER} = 10^{-9}$ by 3--7\% at
30--300~ns. Extrapolating the FPE tail bias measured with sLLG down to $10^{-6}$ (device~A, 3--10~ns), the formula's
write current for $\mathrm{WER} = 10^{-9}$ is estimated to lie within about 3.5\% of sLLG (one standard deviation),
predominantly on the low side. The median current $J_{50}$ is less robust. For device~A at $\alpha = 0.033$, the formula stays within 3\% of sLLG from 1
to 500~ns, but at $\alpha = 0.005$ the error reaches 9.8\% at 1~ns. For device~B ($\Delta_0 = 60$), in-pulse noise
outweighs linearization error except for the shortest pulses, causing Eq.~(\ref{eq:eq23}) to overestimate $J_{50}$ by
4--7\% at the longest pulses within its domain ($\Jref > J^*$) and by up to 10\% beyond it; for device~C, it
underestimates the long-pulse median instead. Finally, even for the shortest pulses tested (1~ns, $J_{50}/J_c$ up to
12), the initial state accounts for at most about half of the outcome variance. The short-pulse skew of
Eq.~(\ref{eq:eq23}) nonetheless matches sLLG because noise early in the pulse is
exponentially amplified and acts as an effective initial condition; as the pulse lengthens, the skew reverses.

The simulation and analysis code was written with an AI coding assistant, as in our earlier work on AI-assisted
simulation and performance engineering~\cite{You2026JMAG,You2026Qiskit,You2026CSD} (see the AI Use Disclosure).
Details of the numerical checks are given in the Supplemental Material (SM)~\cite{SM}.

\section{Model and methods}

\subsection{Macrospin model}

We adopt the macrospin model of Ref.~\cite{Taniguchi2022} (its Sec.~II~B and Table~I), written in SI units. The free
layer has saturation magnetization $M_s = 1.54\times10^6$~A/m, demagnetization factors
$(N_x,N_y,N_z) = (0.0420, 0.0089, 0.9491)$, interface anisotropy field $\mu_0H_i = 1.1554$~T, volume
$V = \pi \times 44 \times 131 \times 2$~nm$^3$ (an elliptical cell with semi-axes of 44 and 131~nm), and gyromagnetic
ratio $\gamma = 1.764\times10^{11}$~rad/(s\,T). These parameters yield an in-plane anisotropy field
$\mu_0H_K = 64.06$~mT along the easy axis $y$ and an effective out-of-plane demagnetizing field $\mu_0H_d = 600.0$~mT
($h_d = H_d/H_K = 9.37$). In units of $\mu_0 M_s H_K V$, the dimensionless energy is
\begin{equation}
e(\bm m) = -\tfrac12 m_y^2 + \tfrac{h_d}{2} m_z^2 ,
\label{eq:energy}
\end{equation}
which has energy minima at $\pm\hat y$ and saddle points at $\pm\hat x$ [Fig.~\ref{fig:device}(b)]. The damping-like
SOT has magnitude $\mu_0 |H_s| = \hbar|\theta_{\rm SH}|J/(2eM_s d)$, with spin Hall angle $\theta_{\rm SH} = -0.34$ and
free-layer thickness $d = 2$~nm, oriented to drive $\bm m$ from $-\hat y$ toward $+\hat y$. At $T = 300$~K, the
thermal stability factor is $\Delta_0 = \mu_0M_sH_KV/(2k_BT) = 431$; we refer to this configuration as device~A. In the
reduced time $\tau = \alpha\gamma\mu_0 H_K t/(1+\alpha^2)$, where $\alpha$ is the Gilbert damping constant, the
deterministic drift on the unit sphere is $\bm v = -\alpha^{-1}\bm m\times\bm h - \bm m\times(\bm m\times\bm h)$, with
effective field $\bm h = -\nabla e + h_s\, \bm m\times\hat y$ and $h_s = |H_s|/H_K$. Because the torque enters via the
effective field in the Gilbert equation, the reduced time includes the factor $1/(1+\alpha^2)$ and the torque acquires
an implicit field-like component of relative strength $\alpha$; no independent field-like SOT is included. Thermal
fluctuations enter with a diffusion coefficient $D = 1/(2\Delta_0)$.

Two characteristic current densities organize the dynamics~\cite{Taniguchi2022}. The initial energy minimum becomes
unstable at $J_c$, defined by $H_s = \alpha(H_K + H_d/2)$, whereas noise-free (zero-temperature) switching sets in at
$J^*$, defined by $H_s = (2\alpha/\pi)\sqrt{H_d(H_K+H_d)}$. For $\alpha = 0.033$ ($0.005$), these give
$J_c = 3.31$ ($0.501$)$\times\Ju$ and $J^* = 3.65$ ($0.553$)$\times\Ju$ [compared with 3.30 (0.50) and 3.65 (0.55) in
Ref.~\cite{Taniguchi2022}].

Because the relatively large cell of Ref.~\cite{Taniguchi2022} yields $\Delta_0 = 431$---far above the
$\Delta_0 \approx 60$ in the range used for memory cells---we retain device~A for direct point-by-point comparison with the
published simulations, and repeat the main calculations for two variants (Sec.~\ref{sec:gen}): a memory-scale cell with
$\Delta_0 = 60$ (device~B) and a device without interface anisotropy (device~C). Table~\ref{tab:devices} summarizes
the parameters of all three devices and indicates where their results appear.

\begin{table}
\caption{\label{tab:devices}Devices studied. Device A is the device of Ref.~\cite{Taniguchi2022}; device B has the same fields with a 7.2 times smaller volume (equivalently a higher temperature); device C is a device without interface anisotropy, modeled with $h_d = 30$ and $\Delta_0$ set to 200. All share $\mu_0H_K$, $\gamma$, and the spin-torque efficiency. Where two values are given they refer to the two damping constants in the order listed. Results: device A in Figs.~\ref{fig:sllg}--\ref{fig:tails} and \ref{fig:asym} and Tables~\ref{tab:sllg} and \ref{tab:tails}; devices B and C in Fig.~\ref{fig:gen}, Table~\ref{tab:gen}, and the SM.}
\begin{ruledtabular}
\begin{tabular}{lccc}
 & A & B & C \\
\hline
$\Delta_0$ & 431 & 60 & 200 \\
$\mu_0H_K$ (mT) & 64.06 & 64.06 & 64.06 \\
$\mu_0H_d$ (mT) & 600 & 600 & 1922 \\
$h_d = H_d/H_K$ & 9.37 & 9.37 & 30 \\
$\alpha$ & 0.033, 0.005 & 0.033, 0.005 & 0.02 \\
$\alpha\Delta_0$ & 14.2, 2.16 & 1.98, 0.30 & 4.00 \\
$J_c$ ($10^{11}$~A/m$^2$) & 3.31, 0.501 & 3.31, 0.501 & 5.64 \\
$J^*$ ($10^{11}$~A/m$^2$) & 3.65, 0.553 & 3.65, 0.553 & 6.85 \\
$J^*/J_c$ & 1.10 & 1.10 & 1.21 \\
\end{tabular}
\end{ruledtabular}
\end{table}

The switching protocol follows Ref.~\cite{Taniguchi2022}: the magnetization begins in thermal equilibrium in well~A, a
square current pulse of duration $t_p$ is applied, the system relaxes for 10~ns at zero current, and the cell is counted
as switched if $m_y > 0$. Here, we draw initial states directly from the Boltzmann distribution rather than relaxing
them with thermal noise; verifying the original noisy-relaxation protocol on four published cases shifts $J_{50}$ by at
most 0.03\% and the transition width by at most 0.35\%~\cite{SM}.

\subsection{The dynamical-regime formula}

Equation~(23) of Ref.~\cite{Taniguchi2022} gives the switching probability as
\begin{equation}
P = \frac{\exp\!\left\{-\Delta_0 \exp\!\left[-2\pi\Delta f\, t_p\left(J/J_c - 1\right)\right]\right\}
 - e^{-\Delta_0}}{1 - e^{-\Delta_0}},
\label{eq:eq23}
\end{equation}
where $\Delta f = \alpha\gamma\mu_0(2H_K+H_d)/(2\pi)$ is the ferromagnetic-resonance linewidth (675~MHz for
$\alpha = 0.033$). Let $J_q$ denote the current at which $P = q/100$. Because Eq.~(\ref{eq:eq23}) has the Gumbel form
as a function of $J$, the skewness of the switching-current distribution---quantified by the asymmetry
$(J_{90}-J_{50})/(J_{50}-J_{10})$---is fixed at 1.569 for every $t_p$~\cite{Gumbel1958}. Since Eq.~(\ref{eq:eq23})
describes switching via noise-free dynamics, its formal domain of validity is $J > J^*$. We therefore define pulse
widths with $\Jref > J^*$ as the domain of Eq.~(\ref{eq:eq23}) and mark points outside it with a dagger in the tables
and with shading in the figures (note that Ref.~\cite{Taniguchi2022} also compares Eq.~(\ref{eq:eq23}) with sLLG
outside this domain). Throughout, $\JT$, $\JF$, and $\Jref$ denote the median switching current $J_{50}$ obtained from
Eq.~(\ref{eq:eq23}), the energy-space FPE, and our sLLG reference, respectively.

\subsection{Energy-space Fokker-Planck equation}

When $\alpha \ll 1$, conservative precession transports probability around constant-energy orbits much faster than
energy evolves, reducing the probability density to a function of the orbit energy $E$
alone~\cite{Freidlin2012,Apalkov2005,Newhall2013,Pinna2013PRB}. Strictly, the energy dissipated per orbit must also be
small compared with $k_BT$, i.e., $\alpha\Delta_0 \ll 1$~\cite{Kalmykov2017}. For device~A, $\alpha\Delta_0 = 14$
($\alpha = 0.033$) and 2.2 ($\alpha = 0.005$), so the accuracy of orbit averaging must be verified against sLLG
(Sec.~\ref{sec:limits}). The constant-energy orbits of Eq.~(\ref{eq:energy}) partition the unit sphere into two wells
(A and B, $-\tfrac12 \le E \le 0$) and two caps around $\pm\hat z$ ($0 \le E \le h_d/2$), joined at the separatrix
$E = 0$. Integrating the two-dimensional FPE over the region enclosed by an orbit yields the probability flux toward
higher energy,
\begin{equation}
F(E) = n\,[S(E) - I(E)] - D\,I(E)\,\frac{dn}{dE},
\label{eq:flux}
\end{equation}
where $n(E)$ is the probability density per unit area on the sphere (constant along each orbit),
$I(E) = \oint|\nabla e|\,dl$ is the damping integral, and $S(E) = (h_s/\alpha)\oint \hat y\cdot\hat{\bm n}\,dl$ is the
energy pumped by the SOT per orbit. By the divergence theorem, both line integrals reduce to area integrals over the
enclosed region: $S(E)$ takes a closed form, and $I(E)$ reduces to a one-dimensional quadrature over the
azimuth~\cite{SM}. These integrals reproduce $J_c$ (where $S = I$ at the well bottom) and $J^*$ (where $S = I$ at the
separatrix) exactly. We discretize Eq.~(\ref{eq:flux}) using finite volumes with Scharfetter-Gummel
fluxes~\cite{Scharfetter1969} and integrate in time using TR-BDF2~\cite{Bank1985}. Each current requires roughly one
second of computation, with grid and time-step convergence better than 0.2\% in $P$~\cite{SM}. For long pulses, we
also evaluate the slowest decay rate $\lambda_1$ to obtain the thermally activated estimate
$P_{\rm TA} = 1 - \exp(-\lambda_1 t_p)$.

\subsection{How much the initial state decides the outcome}

Equation~(\ref{eq:eq23}) assumes that the switching outcome is fixed solely by the initial thermal state. To test this
premise directly, we solve the backward FPE for the committor $q(\varepsilon)$~\cite{E2010,Yu2019}, defined as the
probability that a magnetization starting at energy $\varepsilon$ above the bottom of well~A ends up switched. The
overall switching probability is the average over the initial Boltzmann distribution, $P = \langle q\rangle$, and by
the law of total variance the variance of the binary outcome decomposes as
\begin{equation}
P(1-P) = \mathrm{Var}_{\varepsilon_0}[q(\varepsilon_0)] + \langle q(1-q)\rangle .
\end{equation}
The first term captures the spread arising from different initial states, while the second captures the residual
randomness introduced by thermal noise during the pulse. We define
\begin{equation}
M = \frac{\mathrm{Var}_{\varepsilon_0}[q(\varepsilon_0)]}{P(1-P)} \in [0,1]
\label{eq:memory}
\end{equation}
as the fraction of the outcome variance determined by the initial state. When $M = 1$, $q(\varepsilon)$ is a step
function (every initial state deterministically switches or fails), matching the picture behind Eq.~(\ref{eq:eq23}).
When $M = 0$, $q(\varepsilon)$ is independent of the initial energy and the outcome is decided entirely during the
pulse. We evaluate $M$ at $J_{50}$, noting that its value may differ in the tails of $P(J)$.

\subsection{Stochastic LLG reference}
\label{sec:sllg}

The sLLG simulations use the same drift function as the FPE, integrated with the Stratonovich-Heun scheme, isotropic
tangent-plane noise of strength $\sqrt{2D}$, a 1~ps time step, and exact Boltzmann samples as initial
states~\cite{Brown1963,GarciaPalacios1998}. For each $(\alpha, t_p)$, we simulate $10^5$ trajectories ($5\times10^4$
for $t_p \ge 500$~ns) at each of 13 current values; for devices~B and C, $5\times10^4$ trajectories are used for
$t_p > 30$~ns. The quantiles $J_{10}$, $J_{50}$, and $J_{90}$ are extracted from a local fit. The statistical
uncertainty of $\Jref$ (bootstrap) is about 0.1\% or less in all cases except device~B at $\alpha = 0.005$ and $t_p = 1$~ns (0.13\%), and
halving the time step alters $\Jref$ by about 0.1\% or less~\cite{SM}.
All codes were written with an AI coding assistant and verified as described in the AI Use Disclosure.

\section{Results}

\subsection{Validation against the published simulations}
\label{sec:v6}

We digitized all 4607 sLLG data points across the 16 panels of Figs.~3 and 4 in Ref.~\cite{Taniguchi2022} directly
from the published vector figures. In all 16 panels, the published median switching current agrees with $\Jref$ within
its statistical uncertainty, and the published curves of Eq.~(\ref{eq:eq23}) agree with our evaluation to better than
0.05\% (SM~\cite{SM}, Fig.~S1). Our sLLG implementation and formula evaluation therefore reproduce the median
currents of the original work, confirming that the deviations reported below do not stem from model discrepancies
(the transition widths differ by up to 8\% for reasons we could not resolve; SM~\cite{SM}, Sec.~S4).

\subsection{Accuracy of the formula over three decades of pulse width}

\begin{figure*}
\includegraphics[width=\textwidth]{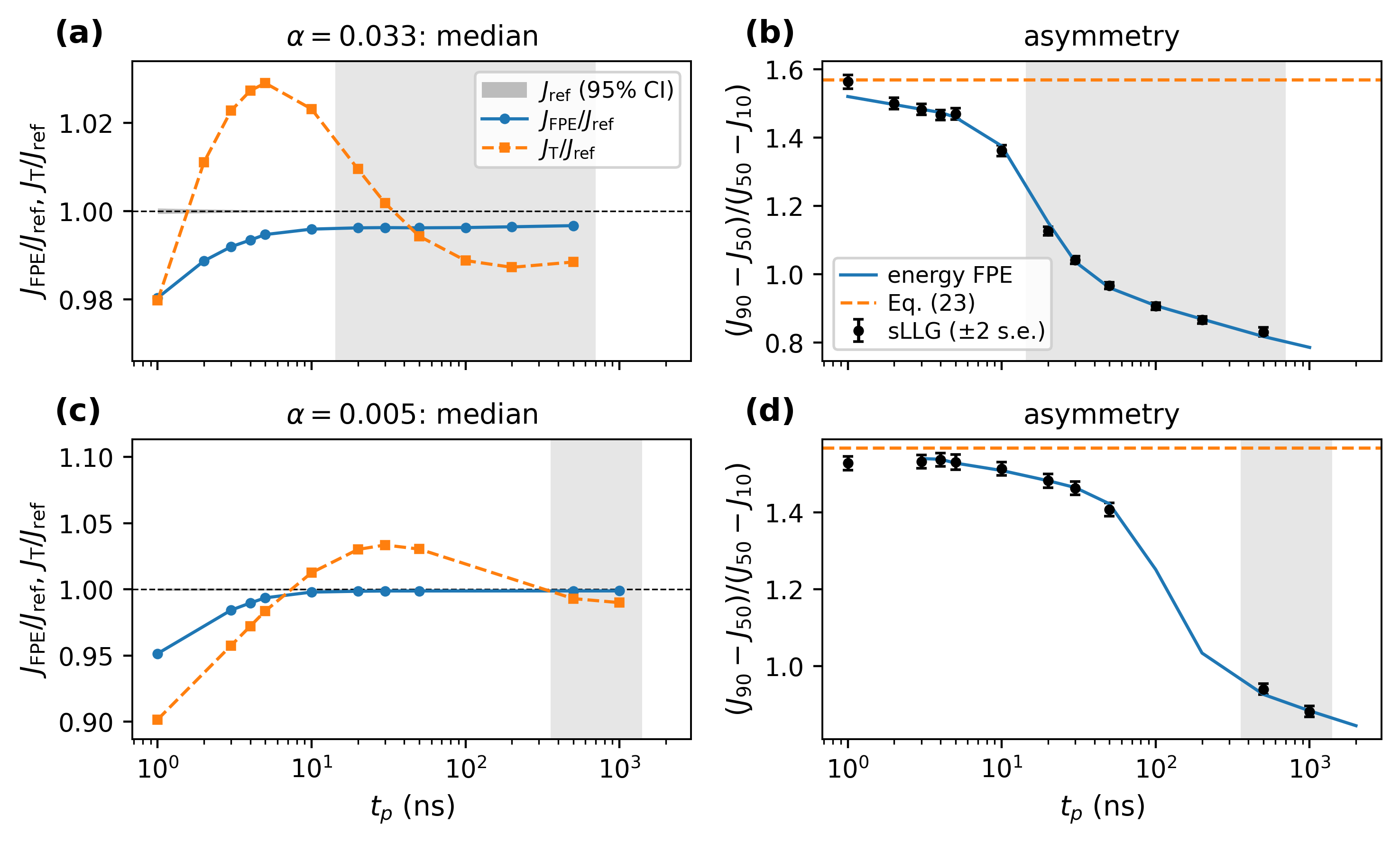}
\caption{\label{fig:sllg}Comparison with sLLG ($\Delta_0 = 431$). (a,c) Median switching current of the energy-space
FPE and of Eq.~(\ref{eq:eq23}) relative to the sLLG reference, $\JF/\Jref$ and $\JT/\Jref$. (b,d) Asymmetry
$(J_{90}-J_{50})/(J_{50}-J_{10})$ from sLLG (points), the FPE (line), and Eq.~(\ref{eq:eq23}) (dashed, 1.569). The
gray band around 1 in (a,c) is the 95\% confidence interval of $\Jref$, below 0.1\%. Shaded: pulse widths with
$\Jref < J^*$, outside the domain of Eq.~(\ref{eq:eq23}). Plotted from the stored result files by a script written
with an AI coding assistant (see AI Use Disclosure).}
\end{figure*}

Figure~\ref{fig:sllg} and Table~\ref{tab:sllg} compare the median switching currents of the energy-space FPE and
Eq.~(\ref{eq:eq23}) against sLLG from 1~ns to 1~$\mu$s; the switching-probability curves $P(J)$ of the FPE and
Eq.~(\ref{eq:eq23}) for 1--50~ns appear in the SM~\cite{SM} (Fig.~S2).

For $\alpha = 0.033$, $\JT/\Jref$ remains between 0.98 and 1.03: Eq.~(\ref{eq:eq23}) underestimates $J_{50}$ at 1~ns,
overestimates it by up to 2.9\% at a few nanoseconds, and underestimates it again beyond roughly 35~ns. For
$\alpha = 0.005$, the same pattern shifts to longer pulse widths with larger amplitude, spanning $-9.8\%$ at 1~ns to
$+3.4\%$ at 30~ns. These deviations far exceed the statistical uncertainty of the sLLG reference. Starting at 20~ns
($\alpha = 0.033$) and at 500 and 1000~ns ($\alpha = 0.005$), $\Jref$ falls below $J^*$, outside the formal domain of
Eq.~(\ref{eq:eq23}) (marked by daggers in Table~\ref{tab:sllg}). Whereas Ref.~\cite{Taniguchi2022} reported the best
agreement at small damping, we find the formula to be less accurate at lower $\alpha$. Because the reduced time unit
$\tau$ scales as $1/\alpha$, part of this discrepancy reflects the same error curve shifted to longer pulses; comparing
at fixed $t_p$ therefore does not isolate the intrinsic effect of damping on the approximations. Meanwhile, the
energy-space FPE agrees with sLLG to within 0.65\% for $t_p \ge 5$~ns. At 1~ns, it switches slightly too easily---by
2\% ($\alpha = 0.033$) and 5\% ($\alpha = 0.005$)---because orbit averaging breaks down under the strong drive of the
shortest pulses, where sLLG serves as the reference. Distribution widths and skewness are examined in
Sec.~\ref{sec:origin}.

\begin{table*}
\caption{\label{tab:sllg}Median switching current of the sLLG reference, $J_{\rm ref}$ (in $10^{11}$~A/m$^2$), the ratios $J_{\rm FPE}/J_{\rm ref}$ and $J_{\rm T}/J_{\rm ref}$, and the sLLG asymmetry $(J_{90}-J_{50})/(J_{50}-J_{10})$ (device A, $\Delta_0 = 431$). Eq.~(\ref{eq:eq23}) gives an asymmetry of 1.569 for all $t_p$. $^\dagger$: $J_{\rm ref} < J^*$, outside the domain of Eq.~(\ref{eq:eq23}). The statistical uncertainty of $J_{\rm ref}$ is below 0.1\% everywhere (SM).}
\begin{ruledtabular}
\begin{tabular}{r|rrrr|rrrr}
 & \multicolumn{4}{c|}{$\alpha = 0.033$} & \multicolumn{4}{c}{$\alpha = 0.005$} \\
$t_p$ (ns) & $J_{\rm ref}$ & $J_{\rm FPE}/J_{\rm ref}$ & $J_{\rm T}/J_{\rm ref}$ & asym & $J_{\rm ref}$ & $J_{\rm FPE}/J_{\rm ref}$ & $J_{\rm T}/J_{\rm ref}$ & asym \\
\hline
1 & 8.498 & 0.980 & 0.980 & 1.56 & 6.122 & 0.952 & 0.902 & 1.53 \\
2 & 5.753 & 0.989 & 1.011 & 1.50 & -- & -- & -- & -- \\
3 & 4.869 & 0.992 & 1.023 & 1.48 & 2.270 & 0.984 & 0.958 & 1.53 \\
4 & 4.441 & 0.993 & 1.027 & 1.47 & 1.806 & 0.990 & 0.972 & 1.54 \\
5 & 4.189 & 0.995 & 1.029 & 1.47 & 1.530 & 0.994 & 0.984 & 1.53 \\
10 & 3.723 & 0.996 & 1.023 & 1.36 & 0.990 & 0.998 & 1.013 & 1.51 \\
20 & 3.525 & 0.996 & 1.010$^\dagger$ & 1.13 & 0.730 & 0.999 & 1.030 & 1.48 \\
30 & 3.468 & 0.996 & 1.002$^\dagger$ & 1.04 & 0.647 & 0.999 & 1.034 & 1.46 \\
50 & 3.427 & 0.996 & 0.994$^\dagger$ & 0.97 & 0.584 & 0.999 & 1.030 & 1.41 \\
100 & 3.395 & 0.996 & 0.989$^\dagger$ & 0.91 & -- & -- & -- & -- \\
200 & 3.375 & 0.996 & 0.987$^\dagger$ & 0.87 & -- & -- & -- & -- \\
500 & 3.356 & 0.997 & 0.988$^\dagger$ & 0.83 & 0.515 & 0.999 & 0.993$^\dagger$ & 0.94 \\
1000 & -- & -- & -- & -- & 0.511 & 0.999 & 0.990$^\dagger$ & 0.88 \\
\end{tabular}
\end{ruledtabular}
\end{table*}

\subsection{Why the formula works: two approximations of opposite sign}

To disentangle the two approximations in Eq.~(\ref{eq:eq23}), we introduce an intermediate \emph{deterministic map}
(energy-space map): thermal noise enters solely through the initial Boltzmann distribution, as in
Eq.~(\ref{eq:eq23}), but each state evolves under the exact orbit-averaged energy flow rather than the linearized
one~\cite{Shukla2020}. The map thus differs from Eq.~(\ref{eq:eq23}) solely by the linearization, while the full FPE
differs from the map solely by the noise during the pulse.

\begin{figure*}
\includegraphics[width=\textwidth]{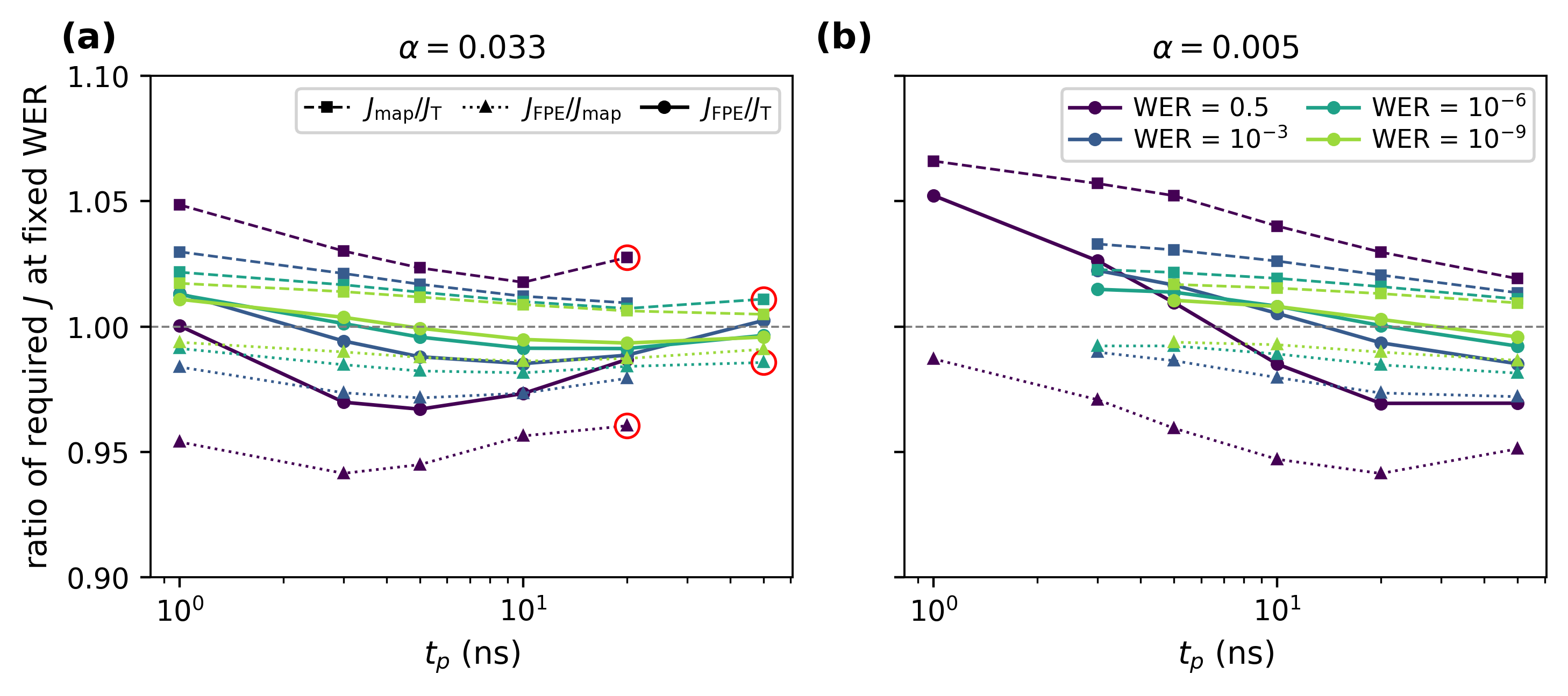}
\caption{\label{fig:decomp}The error of Eq.~(\ref{eq:eq23}) split into the linearization error (deterministic map
vs Eq.~(\ref{eq:eq23})) and the effect of noise during the pulse (full FPE vs map), with the net result (full FPE vs
Eq.~(\ref{eq:eq23})), as ratios of the current required for a given error rate. Red circles: points where the map's
median is pinned at $J^*$ (the noise-free dynamics switches only above $J^*$), so the sign of the split there is not
a test. Plotted from the stored result files by a script written with an AI coding assistant (see AI Use Disclosure).}
\end{figure*}

Figure~\ref{fig:decomp} separates these two contributions to the required current at fixed error rate. Linearizing the
escape time causes Eq.~(\ref{eq:eq23}) to underestimate the required current, because it omits the time needed to
travel from the vicinity of the energy minimum to the saddle. Conversely, thermal noise during the pulse lowers the
required current, because energy diffusion---amplified by the pumping drift (Sec.~\ref{sec:origin})---allows part of
the ensemble to reach the separatrix earlier than deterministic flow predicts. At $P = 0.5$, both effects have
comparable magnitudes (linearization: 2--7\%; in-pulse noise: 1--6\%, from the energy-space calculation, which
uses its own current grid, so its FPE medians differ from Table~\ref{tab:sllg} by up to 0.3\%) and thus largely
cancel. Repeating this decomposition at $P = 0.5$ without orbit averaging---using a noise-free LLG map and
sLLG---yields the same signs at every pulse width within the domain ($\Jref > J^*$)~\cite{SM}. Among the decomposed
pulse widths (1--20~ns), only $\alpha = 0.033$ at 20~ns falls outside the domain; there, the deterministic map is
pinned at $J^*$, so the sign of the linearization error follows by definition rather than serving as an independent
test. The cancellation is only partial and breaks down when one effect dominates, most notably for $\alpha = 0.005$ at
1~ns. While both signs were anticipated qualitatively in Ref.~\cite{Taniguchi2022}, this decomposition quantifies their
individual magnitudes.

\subsection{Write-error-rate tails}

\begin{figure*}
\includegraphics[width=\textwidth]{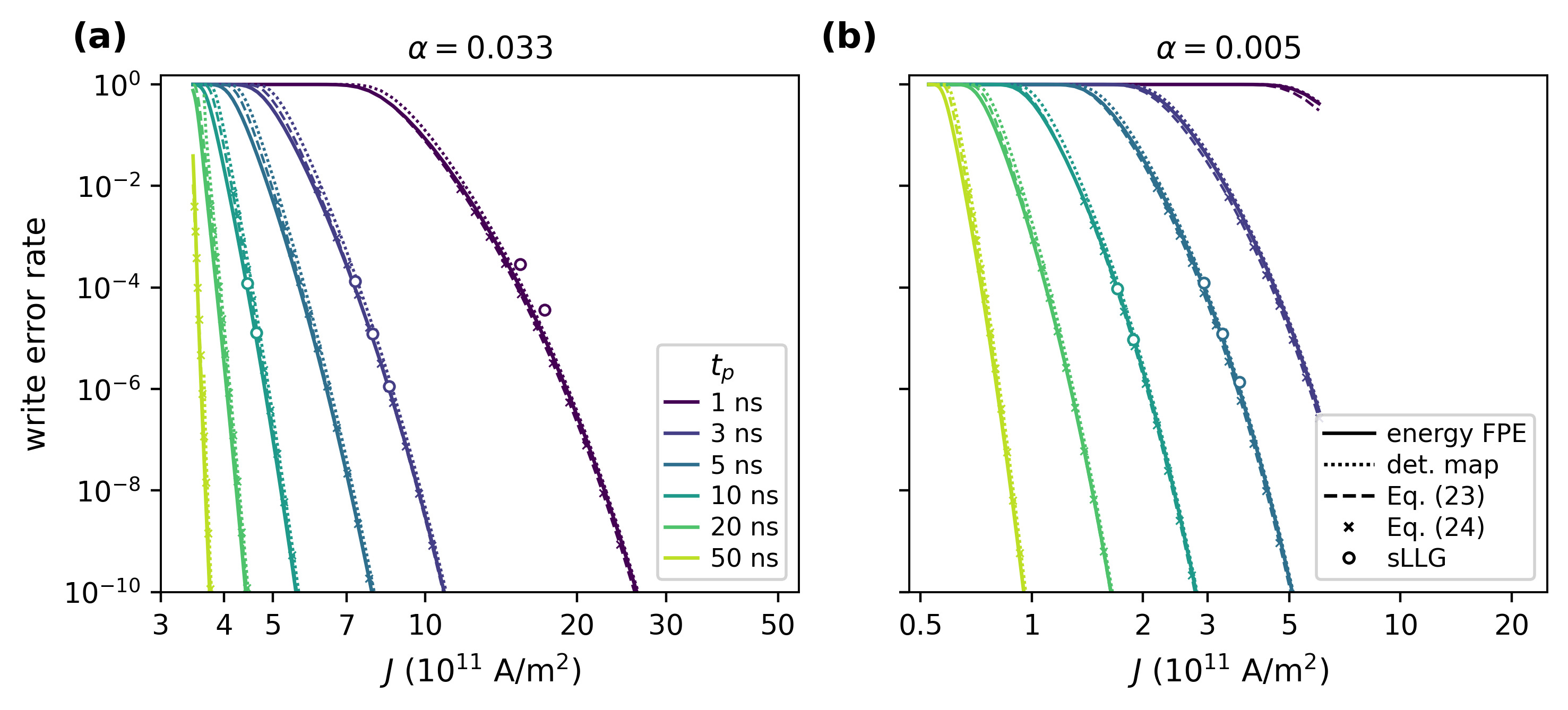}
\caption{\label{fig:tails}Write error rate from the energy-space FPE (solid), the deterministic map (dotted), and
Eq.~(\ref{eq:eq23}) (dashed). Open circles: sLLG at the currents where the FPE gives $10^{-4}$, $10^{-5}$, and
$10^{-6}$. Plotted from the stored result files by a script written with an AI coding assistant (see AI Use
Disclosure).}
\end{figure*}

Figure~\ref{fig:tails} and Table~\ref{tab:tails} extend the comparison down to $\mathrm{WER} = 10^{-9}$, a regime
accessible only to the FPE. In energy space, both approximations shrink in the tail relative to $P = 0.5$, keeping
Eq.~(\ref{eq:eq23}) within 1.1\% of the FPE at all pulse widths computed from 3~ns ($\alpha = 0.033$) and 5~ns
($\alpha = 0.005$) to 50~ns. To verify the FPE tail, we performed sLLG checks at
$\mathrm{WER} = 10^{-4}$ to $10^{-6}$ (using up to $10^8$ trajectories per point). For $t_p = 3$--10~ns, the FPE and
sLLG agree to within about 1.3\% in required current with no systematic drift toward lower WER. In nearly all checks,
the FPE tail slightly underestimates the required current relative to sLLG---by up to 1.3\% here and 2.5\% for
device~B (Sec.~\ref{sec:gen}). Extrapolating this bias linearly in $\log\mathrm{WER}$ places Eq.~(\ref{eq:eq23}) within
about 3.5\% of sLLG at $\mathrm{WER} = 10^{-9}$ at the points checked (3--10~ns; one standard deviation, 5.5\% at
two), with the largest deviations on the low side, where write failures occur~\cite{SM}. This is a three-decade
extrapolation that assumes the bias keeps changing linearly in $\log\mathrm{WER}$; it is an estimate, not a bound.
At 1~ns, however, the FPE tail itself requires 5--6\% less current than sLLG, indicating that reliable
tail design for nanosecond pulses still requires sLLG.

\begin{table}
\caption{\label{tab:tails}Current for a write error rate of $10^{-9}$ from the energy-space FPE ($J$, in $10^{11}$~A/m$^2$, device A) and ratios of required currents: deterministic map / Eq.~(\ref{eq:eq23}) (linearization), FPE / map (noise during the pulse), and FPE / Eq.~(\ref{eq:eq23}) (net). $^\dagger$Not reliable: at 1~ns sLLG requires 5--6\% more current than the FPE.}
\begin{ruledtabular}
\begin{tabular}{rrrrrr}
$\alpha$ & $t_p$ (ns) & $J$ & map/T & FPE/map & FPE/T \\
\hline
0.033 & 1$^\dagger$ & 24.47 & 1.017 & 0.994 & 1.011 \\
0.033 & 3 & 10.31 & 1.014 & 0.990 & 1.004 \\
0.033 & 5 & 7.48 & 1.012 & 0.988 & 0.999 \\
0.033 & 10 & 5.37 & 1.009 & 0.986 & 0.995 \\
0.033 & 20 & 4.32 & 1.006 & 0.987 & 0.993 \\
0.033 & 50 & 3.71 & 1.005 & 0.991 & 0.996 \\
0.005 & 5 & 4.73 & 1.017 & 0.994 & 1.010 \\
0.005 & 10 & 2.61 & 1.015 & 0.993 & 1.008 \\
0.005 & 20 & 1.55 & 1.013 & 0.990 & 1.003 \\
0.005 & 50 & 0.92 & 1.009 & 0.987 & 0.996 \\
\end{tabular}
\end{ruledtabular}
\end{table}

\subsection{A device with a smaller thermal stability factor and a device without interface anisotropy}
\label{sec:gen}

\begin{figure*}
\includegraphics[width=\textwidth]{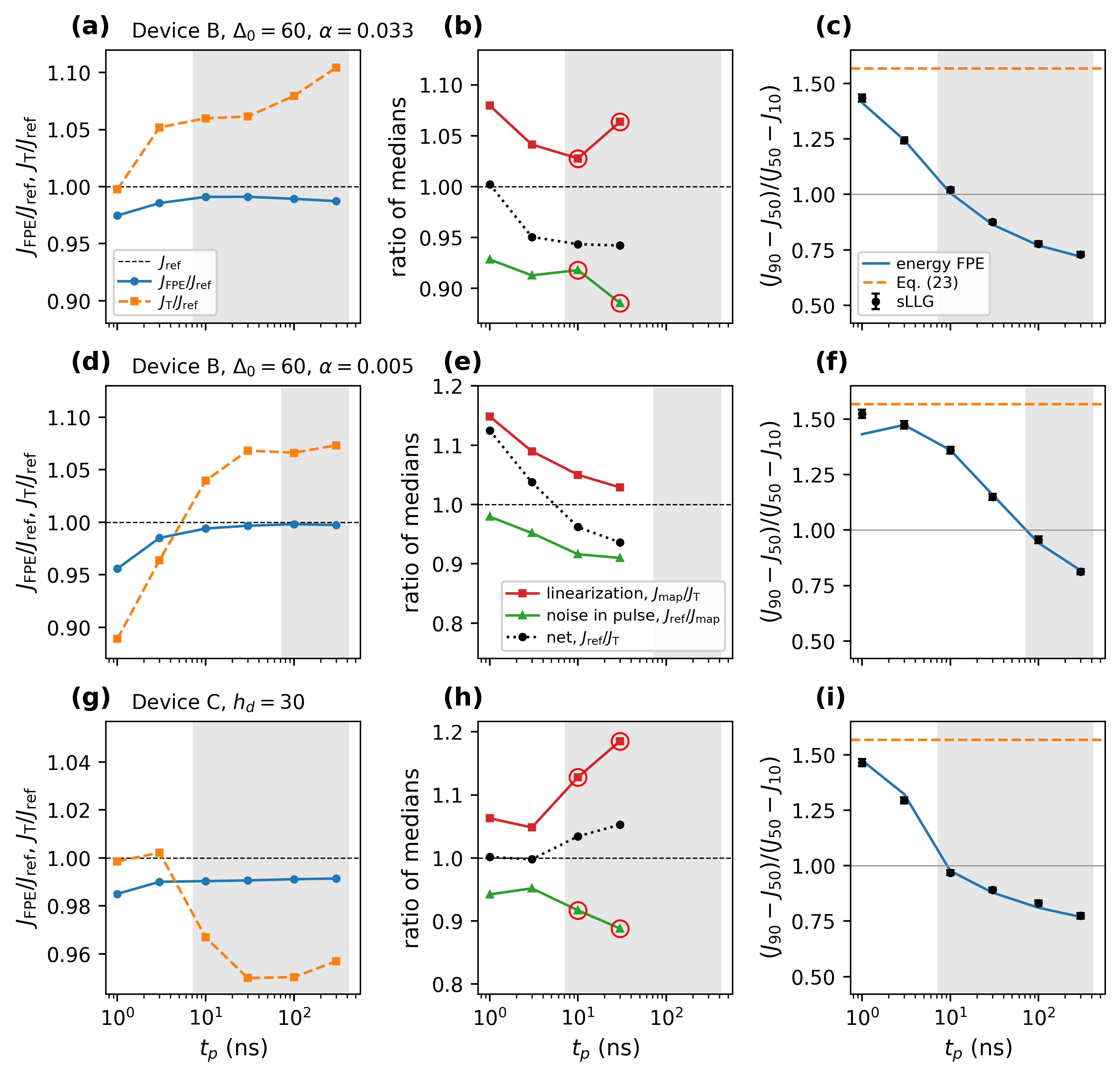}
\caption{\label{fig:gen}Device B ($\Delta_0 = 60$) with $\alpha = 0.033$ (a--c) and $0.005$ (d--f), and device C
($h_d = 30$, g--i). (a,d,g) Median current of the energy-space FPE and of Eq.~(\ref{eq:eq23}) relative to sLLG.
(b,e,h) Decomposition at $P = 0.5$ without orbit averaging: linearization (noise-free LLG map vs
Eq.~(\ref{eq:eq23})), noise during the pulse (sLLG vs map), and their product (net, $J_{\rm ref}/J_{\rm T}$); not
computed for 100 and 300~ns. Red circles: pinned map (step-like threshold at or just above $J^*$), where the sign of
the split is not a test. (c,f,i) Asymmetry; at 1~ns the FPE deviates from sLLG because the orbit average fails for the
shortest pulses. Shaded: pulse widths with $J_{\rm ref} < J^*$, outside the domain of Eq.~(\ref{eq:eq23}), where the
noise-free dynamics does not switch at $J_{\rm ref}$. Plotted from the stored result files by a script written with an
AI coding assistant (see AI Use Disclosure).}
\end{figure*}

To test whether these conclusions generalize beyond Ref.~\cite{Taniguchi2022}, we repeated the sLLG, FPE, and LLG-map
calculations for two variants (Table~\ref{tab:gen}, Fig.~\ref{fig:gen}). Device~B retains the anisotropy fields and
demagnetizing factors of device~A but reduces the volume by a factor of 7.2 so that $\Delta_0 = 60$ (equivalent to an
elevated temperature rather than a rescaled geometry), evaluated at both damping constants. Device~C represents a cell
without interface anisotropy, modeled with $h_d = 30$ ($\Delta_0 = 200$, $\alpha = 0.02$). Before running device~B, we
recorded explicit criteria specifying which outcomes would restrict each conclusion to device~A; these criteria and
outcomes are detailed in the SM~\cite{SM}, and the record, with its date and version-control commit, is included in
the data release~\cite{YouZenodo2026}.

\textit{Median of device~B.} The energy-space FPE agrees with sLLG to within 0.6\% ($\alpha = 0.005$) and 1.3\%
($\alpha = 0.033$) for $t_p \ge 10$~ns; its bias keeps the same sign as at $\Delta_0 = 431$ and grows slightly at long
pulses for the larger damping (Sec.~\ref{sec:limits}). In contrast, Eq.~(\ref{eq:eq23}) overestimates $J_{50}$ for
longer pulses [Fig.~\ref{fig:gen}(a,d)]: within its domain, it is 5.2\% too high at 3~ns ($\alpha = 0.033$) and 4.0\%
and 6.8\% too high at 10 and 30~ns ($\alpha = 0.005$), rising to 6--10\% beyond $J^*$. Where the LLG map is unpinned
[Fig.~\ref{fig:gen}(b,e)], the decomposition clarifies the cause: both approximations retain their signs, but in-pulse
noise reduces the required current by 8--9\% (3~ns for $\alpha = 0.033$; 10 and 30~ns for $\alpha = 0.005$), whereas
linearization raises it by only 3--5\%. Because thermal noise during the pulse is stronger at smaller $\Delta_0$, the
error cancellation seen in device~A breaks down. Linearization dominates only at the shortest pulses: at
$\alpha = 0.005$, Eq.~(\ref{eq:eq23}) is 11\% too low at 1~ns (linearization $+14.9\%$, noise $-2.1\%$) and 3.6\% too
low at 3~ns ($+9.0\%$, $-4.8\%$); at $\alpha = 0.033$ and 1~ns, the two nearly cancel ($+8.0\%$, $-7.2\%$). Consistent with the
FPE, the sLLG asymmetry decreases monotonically from 1.4--1.5 at 1~ns, crossing below 1 just above 10~ns
($\alpha = 0.033$) and below 100~ns ($\alpha = 0.005$) [Fig.~\ref{fig:gen}(c,f); Sec.~\ref{sec:origin}].

\textit{Tail of device~B.} At $\mathrm{WER} = 10^{-9}$, both approximations shrink again, mirroring device~A: in energy
space, linearization increases the required current by 0.5--1.8\% while in-pulse noise reduces it by 0.4--1.3\%. The
errors largely cancel, keeping Eq.~(\ref{eq:eq23}) within 1\% of the FPE from 3~ns ($\alpha = 0.033$) or 10~ns
($\alpha = 0.005$) up to 100~ns (Table~\ref{tab:gen}), and 1.8\% too high at 300~ns ($\alpha = 0.033$). The
corresponding device~A values appear in Table~\ref{tab:tails}. Independent sLLG tail checks at $\mathrm{WER} = 10^{-3}$
to $10^{-6}$ confirm the FPE tail to within 0.7\% in current at 10~ns; at 3~ns, the FPE requires up to 2.5\% less
current than sLLG, which indicates the size of the error to be expected in its $10^{-9}$ extrapolation for short
pulses~\cite{SM}.

\textit{Device~C.} As in device~A, the energy-space FPE remains within 1\% of sLLG for $t_p \ge 10$~ns, and the
asymmetry drops below 1 at long pulses. However, Eq.~(\ref{eq:eq23}) underestimates $J_{50}$ by 3--5\% from 10~ns
onward---opposite in sign to device~B and larger than the 0.6--1.3\% underestimate of device~A at 50--500~ns
($\alpha = 0.033$). All of these points lie outside the formal domain: $J_{50}$ falls between $J_c$ and $J^*$, where
deterministic dynamics supports a stable precession orbit and switching requires $J > J^*$, whereas thermal activation
over the confining ``pumped-well'' barrier (Sec.~\ref{sec:origin}) enables sLLG switching well below $J^*$. Because
device~C differs simultaneously from device~A in $h_d$, $\Delta_0$, and $\alpha$, we do not attribute this difference
to a single parameter; rather, it demonstrates that the sign of the formula's long-pulse median error is device
dependent. The tail cancellation does not carry over either: at $\mathrm{WER} = 10^{-9}$, Eq.~(\ref{eq:eq23}) agrees
with the FPE to within 0.3\% up to 10~ns but requires 3.2\% too little current at 30~ns and 6.7\% at 100 and 300~ns
(Table~\ref{tab:gen}), an underestimate that would cause write failures.

\begin{table*}
\caption{\label{tab:gen}Devices B ($\Delta_0 = 60$, $h_d = 9.37$) and C ($\Delta_0 = 200$, $\alpha = 0.02$, $h_d = 30$): median ratios $J_{\rm FPE}/J_{\rm ref}$ (FPE) and $J_{\rm T}/J_{\rm ref}$ (T), the sLLG asymmetry, and the ratio of the formula to the FPE at WER $= 10^{-9}$ (T$_9$). $^\dagger$: $J_{\rm ref} < J^*$, outside the domain of Eq.~(\ref{eq:eq23}). $^\ddagger$Not reliable: at 1~ns the orbit average fails (SM). Full data in the SM. Device~A (Table~\ref{tab:devices}) is not repeated here: its FPE, T, and asym values are in Table~\ref{tab:sllg}, and its WER $= 10^{-9}$ comparison is in Table~\ref{tab:tails} (given there as FPE/T, the inverse of T$_9$).}
\begin{ruledtabular}
\begin{tabular}{r|rrrr|rrrr|rrrr}
 & \multicolumn{4}{c|}{B, $\alpha = 0.033$} & \multicolumn{4}{c|}{B, $\alpha = 0.005$} & \multicolumn{4}{c}{C} \\
$t_p$ (ns) & FPE & T & asym & T$_9$ & FPE & T & asym & T$_9$ & FPE & T & asym & T$_9$ \\
\hline
1 & 0.975 & 0.998 & 1.43 & 0.990$^\ddagger$ & 0.956 & 0.889 & 1.52 & -- & 0.985 & 0.999 & 1.46 & 1.003$^\ddagger$ \\
3 & 0.986 & 1.052 & 1.24 & 0.996 & 0.985 & 0.964 & 1.47 & -- & 0.990 & 1.002 & 1.29 & 1.000 \\
10 & 0.991 & 1.060$^\dagger$ & 1.02 & 1.004 & 0.994 & 1.040 & 1.36 & 0.992 & 0.990 & 0.967$^\dagger$ & 0.97 & 1.001 \\
30 & 0.991 & 1.061$^\dagger$ & 0.88 & 1.002 & 0.997 & 1.068 & 1.15 & 1.000 & 0.991 & 0.950$^\dagger$ & 0.89 & 0.968 \\
100 & 0.989 & 1.080$^\dagger$ & 0.78 & 0.998 & 0.998 & 1.066$^\dagger$ & 0.96 & 1.005 & 0.991 & 0.950$^\dagger$ & 0.83 & 0.933 \\
300 & 0.987 & 1.104$^\dagger$ & 0.73 & 1.018 & 0.997 & 1.073$^\dagger$ & 0.81 & 0.999 & 0.991 & 0.957$^\dagger$ & 0.77 & 0.933 \\
\end{tabular}
\end{ruledtabular}
\end{table*}

\subsection{Shape of the distribution and the role of the initial state}
\label{sec:origin}

The switching-current asymmetry [Fig.~\ref{fig:sllg}(b,d)] highlights the sharpest qualitative difference between the
models. While Eq.~(\ref{eq:eq23}) fixes the asymmetry at 1.569 for all pulse widths, sLLG approaches 1.569 only at the
shortest pulses and then falls steadily through 1 (near 40~ns for $\alpha = 0.033$) down to 0.83 at 500~ns, reversing
the skew from a high-current tail to a low-current tail. The energy-space FPE follows this transition for devices~A,
B, and C from a few nanoseconds on [Fig.~\ref{fig:gen}(c,f,i)]; at 1~ns, where the orbit average fails, it
deviates. Although a similar skew reversal has been observed experimentally in
in-plane STT switching~\cite{Zhao2012}, our analysis quantifies its full trajectory and physical origin for SOT
switching. In addition, the transition width $J_{90} - J_{10}$ predicted by Eq.~(\ref{eq:eq23}) is consistently too
narrow---by 6--14\% at 1--5~ns and by roughly a factor of 2 at 50~ns. At even longer pulses, the FPE width saturates
at its thermally activated limit, whereas Eq.~(\ref{eq:eq23}) keeps shrinking as $1/t_p$ (SM~\cite{SM}, Sec.~S8 and
Fig.~S3).

The two asymptotic asymmetry values arise naturally from extreme-value statistics~\cite{Gumbel1958}. Deterministic
escape from an exponentially distributed initial displacement yields a Gumbel-max distribution with asymmetry 1.569.
Conversely, Poisson escape over a barrier during the pulse, $1 - P = \exp(-\lambda t_p)$ with $\ln\lambda$ linear in
$J$, yields a Gumbel-min distribution with asymmetry $1/1.569 = 0.637$.

\begin{figure*}
\includegraphics[width=\textwidth]{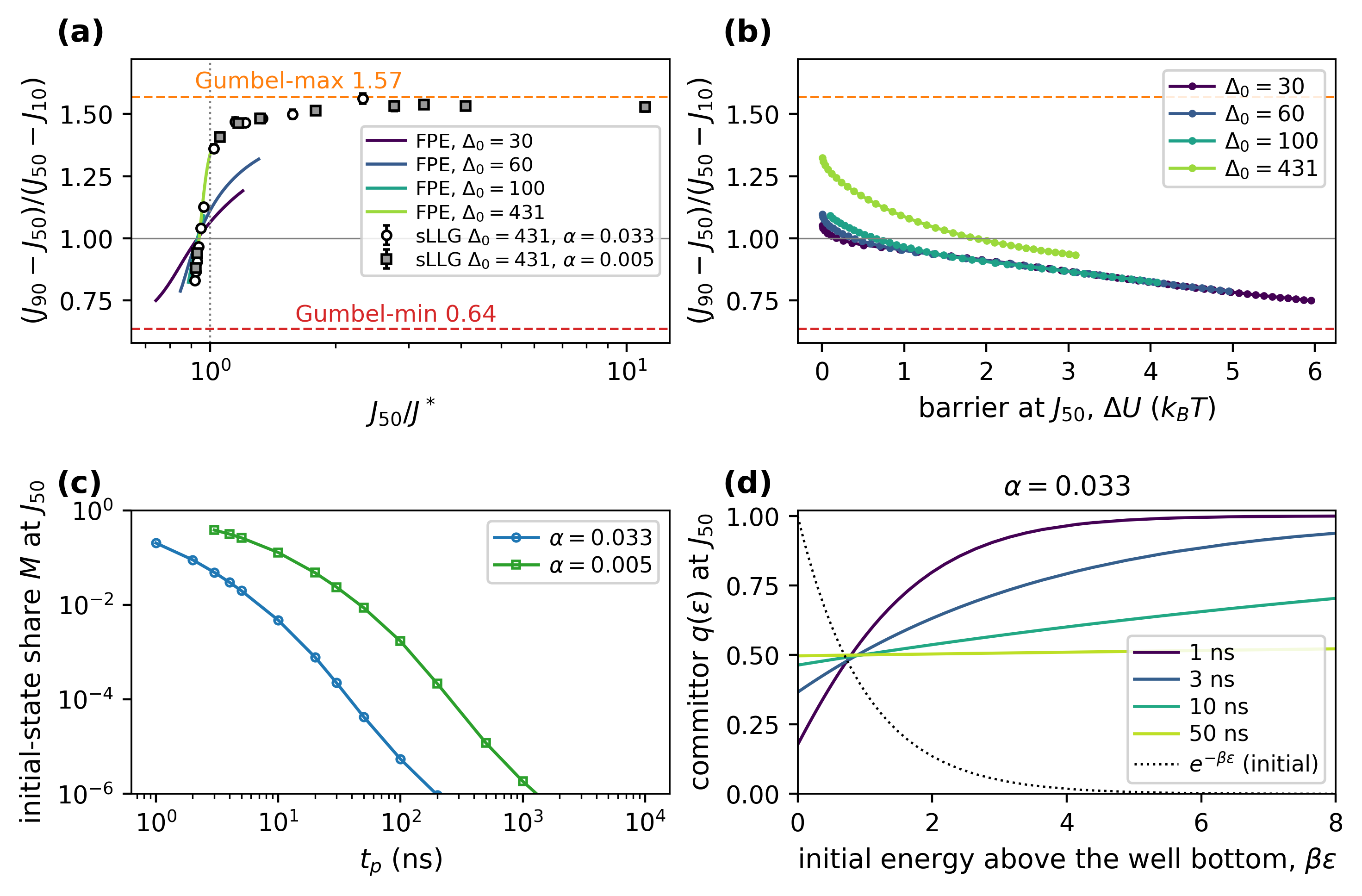}
\caption{\label{fig:asym}Origin of the asymmetry ($\alpha = 0.033$ unless noted). (a) Asymmetry versus $J_{50}/J^*$
from the energy-space FPE for several $\Delta_0$ and from sLLG at $\Delta_0 = 431$; dashed lines: Gumbel-max (1.569)
and Gumbel-min (0.637) limits. (b) Asymmetry versus the barrier of the pumped well at $J_{50}$. (c) Initial-state share
$M$ at $J_{50}$, Eq.~(\ref{eq:memory}). (d) Committor $q(\varepsilon)$ at $J_{50}$ for several pulse widths, with the
initial Boltzmann weight, versus the initial energy above the well bottom in units of $k_BT$ ($\beta = 1/k_BT$).
Plotted from the stored result files by a script written with an AI coding assistant (see AI Use Disclosure).}
\end{figure*}

Figure~\ref{fig:asym}(c,d) plots the initial-state variance share $M$ defined in Eq.~(\ref{eq:memory}). Even at the
shortest pulses, the initial state accounts for only 20--50\% of the outcome variance at $J_{50}$ (reaching at most
52\% for $\alpha = 0.005$ at 1~ns, from sLLG replicas retaining the full initial state). For longer pulses, the
committor flattens and $M$ vanishes. Full sLLG replicas incorporating the initial precession phase confirm these
values~\cite{SM}. Thus, the core premise of Eq.~(\ref{eq:eq23})---that the initial state determines the switching
outcome---does not hold even where its asymmetry matches sLLG. Instead, the short-pulse asymmetry stays near 1.569
because thermal noise injected early in the pulse near the unstable minimum is exponentially amplified, acting as an
effective initial condition; mid-pulse branching of sLLG replicas shows that about 80\% of the outcome variance is
fixed by the magnetization state at half the pulse duration in the two cases tested, partly supporting this
picture~\cite{SM}. For
$J_c < J < J^*$, the SOT converts the energy minimum into a stable precession orbit inside a ``pumped well'' with
barrier height $\Delta U$ [Fig.~\ref{fig:asym}(b)], and as $\Delta U$ grows with pulse width, the asymmetry evolves
toward the Gumbel-min limit.

While Ref.~\cite{Taniguchi2022} distinguished a dynamical regime (carrying the skew of Eq.~(\ref{eq:eq23})) from a
thermally activated regime (with opposite skew) to interpret experiments, the FPE resolves the continuous crossover
and locates where the asymmetry crosses 1. For $\alpha = 0.033$ and $\Delta_0 = 30$--431, this crossing shifts from
5.5 to 37~ns yet consistently occurs near $J_{50} \approx 0.93$--$0.94\,J^*$, so that for $\Delta_0 \approx 60$ the
skew already reverses near 10~ns (SM~\cite{SM}, Sec.~S9 and Table~S5).

\section{Limits of the energy-space description}
\label{sec:limits}

The orbit-averaged FPE rests on the assumption that the energy change per precession orbit is small compared with
$k_BT$. We quantified the resulting bias in two ways: against a two-dimensional (2D) finite-volume FPE at reduced
thermal stability factors ($\Delta_0 = 20$--40, where $\alpha\Delta_0 \approx 0.7$--1.3 for $\alpha = 0.033$ rather
than 14) and directly against sLLG at the full device parameters. In all cases, orbit averaging causes the system to
switch slightly too easily, producing a negative current bias of a few percent for short pulses (1--3~ns). In the
thermally activated regime, the bias for device~A is 0.1--0.4\% (rising to 0.5\% at $\alpha = 0.066$) and grows
monotonically with $\alpha$, consistent with a finite-damping error of the orbit average~\cite{Kalmykov2017,SM}. For
device~B ($\Delta_0 = 60$), the thermally activated bias increases to 1.1--1.3\% at $\alpha = 0.033$.

Every conclusion drawn above concerns deviations of Eq.~(\ref{eq:eq23}) that exceed this orbit-averaging bias, with
three explicitly bounded exceptions: (i) the shortest pulses ($t_p \le 3$~ns), where we rely on sLLG directly; (ii)
$\alpha = 0.033$ at 30~ns in device~A, where the formula's deviation (0.2\%) falls below the bias; and (iii) the
agreement between Eq.~(\ref{eq:eq23}) and the FPE at $\mathrm{WER} = 10^{-9}$, which is smaller than the FPE tail bias
estimated from sLLG checks (Sec.~III~D). Finally, like Ref.~\cite{Taniguchi2022}, our macrospin model omits
nonuniform magnetization reversal, Joule heating, and any independent field-like SOT; these physical effects lie
outside the present error budget.

\section{Conclusions}
\label{sec:conc}

We have established a quantitative error budget for the dynamical-regime switching formula of in-plane (type-Y) SOT
memory~\cite{Taniguchi2022} by combining an energy-space FPE with large-scale sLLG simulations on the same macrospin
model. For the original device ($\Delta_0 = 431$) at $\alpha = 0.033$, the formula keeps the median switching current
$J_{50}$ within 3\% of sLLG from 1 to 500~ns because its two approximations---linearizing the escape time and
neglecting thermal noise during the pulse---shift the required current in opposite directions and largely cancel; at
$\alpha = 0.005$, the cancellation fails at 1~ns, where the error reaches 10\%. This cancellation is only partial, however: the predicted transition width is far too narrow for long
pulses, and the fixed Gumbel-max asymmetry (1.569) fails to capture the skew reversal seen in both sLLG and the FPE.
Directly testing the formula's premise reveals that the initial thermal state determines at most about half of the
outcome variance even for the shortest pulses tested, whereas roughly 80\% is fixed by the state at mid-pulse in the two
cases examined.

When the thermal stability factor is lowered to a memory-scale value ($\Delta_0 = 60$), the error cancellation in
$J_{50}$ breaks down: in-pulse noise outweighs linearization error except at the shortest pulses, causing
Eq.~(\ref{eq:eq23}) to overestimate $J_{50}$ by 4--7\% at the longest pulses within its domain and by up to 10\%
beyond it. Conversely, for
a device without interface anisotropy ($h_d = 30$), it underestimates the long-pulse median by 3--5\%. At the target
design point of $\mathrm{WER} = 10^{-9}$, both approximations shrink and cancel again for devices~A and B, keeping
Eq.~(\ref{eq:eq23}) within about 1\% of the FPE at all pulse widths computed from 3 to 50~ns ($\Delta_0 = 431$)
and from 3 to 100~ns ($\Delta_0 = 60$); for device~C, the current that the formula gives for $\mathrm{WER} = 10^{-9}$
is 3--7\% too low at 30--300~ns. Because the energy-space
FPE bridges the dynamical and thermally activated regimes seamlessly without fitting parameters, it extends the error
budget down to $\mathrm{WER} = 10^{-9}$ for pulses of a few nanoseconds and longer, once cross-checked against sLLG to
$10^{-6}$ (with the caveat that the final three decades rely on extrapolating the residual bias).

\textit{Implications for device design.}
(1) For setting write currents at $\mathrm{WER} = 10^{-9}$, Eq.~(\ref{eq:eq23}) agrees with the FPE to within about
1\% at all pulse widths computed from 3 to 50~ns for $\Delta_0 = 431$ and from 3 to 100~ns for $\Delta_0 = 60$,
but for device~C it is 3--7\% low at 30--300~ns, so a device-specific check is required, as for the median. A margin of about 3.5\% (5.5\% at
two standard deviations) covers the extrapolated FPE tail bias, which predominantly underestimates the required
current, at the device-A points checked (3--10~ns); for other pulse widths and devices, the tail bias was not
extrapolated.
(2) For predicting the median current $J_{50}$, the formula reaches 3\% accuracy only at large $\Delta_0$ (here 431)
and higher damping ($\alpha = 0.033$). For memory-scale $\Delta_0$, low damping, or the shortest pulses, it should be
corrected using the FPE or sLLG; because the sign of its long-pulse median error is device dependent, a
device-specific check is required.
(3) The formula's transition width and fixed asymmetry should not be used to interpret or extrapolate long-pulse data.
(4) For WER targets far below the reach of brute-force sLLG, the energy-space FPE is the practical tool for pulse
widths of a few nanoseconds and longer, whereas nanosecond-pulse tail design requires sLLG because orbit averaging
breaks down there.

\begin{acknowledgments}
This work was supported by the National Research Foundation of Korea (NRF) (No. RS-2026-25472340,
RS-2025-25463492) and the Strategic Research Program under the DGIST R\&D Program (26-SR-01) of the Ministry of
Science and ICT.
\end{acknowledgments}

\section*{Data availability}
The source code, the parameter files, the result files (CSV) and the scripts that generate every table, figure and
number of this paper are openly available on Zenodo (DOI: 10.5281/zenodo.25709785)~\cite{YouZenodo2026}.
The release also contains the record of the criteria fixed before the calculations, with their dates and
version-control commits (\texttt{paper/b2/preregistration\_b2.md}), and the results of an earlier variant
($\Delta_0 = 100$, $\alpha = 0.01$) that device~B replaced (SM, Sec.~S7). The digitized data of
Ref.~\cite{Taniguchi2022} used in Sec.~\ref{sec:v6} are included; the published PDF from which they were read is not.

\section*{Conflict of interest}
The author declares no conflict of interest.

\section*{AI Use Disclosure}
The simulation and analysis code (energy-space FPE, sLLG, 2D finite-volume FPE, analysis and plotting scripts), the
automated number check, and drafts of the manuscript text were produced with Claude Code (Anthropic, versions
2.1.337--2.1.358), using the Claude Opus 5.5 model. Delegated subtasks used Claude Sonnet 5.5 (literature searches
and summaries, checks of bibliographic data, revision of plotting scripts, documentation of the code release) and
Claude Haiku 5.5 (retrieval of web pages). The author defined the research questions, the device parameters and the tests, and
directed the work. The output was verified as follows: the sLLG and FPE results, computed by separate code paths
from one shared drift function, were compared with each other and with the published sLLG data of
Ref.~\cite{Taniguchi2022} (Sec.~\ref{sec:v6}); convergence in time step, mesh and sample size was checked as
described in the SM; the conditions under which a claim would be withdrawn were written down before the additional
calculations were run; every result number in the text and tables was compared with the stored result files
(automatically, with reworded sentences re-located and checked by hand); the bibliographic data were checked against the Crossref records;
and the manuscript was reviewed by separate AI instances that were given the code and the manuscript but not the
conclusions. The author takes full responsibility for the content.

\bibliography{refs}

\end{document}